\documentclass[aip,cha,amsmath,amssymb,reprint]{revtex4-1}%

\usepackage{iftex}
\ifPDFTeX
  \usepackage[utf8]{inputenc}
  \usepackage[T1]{fontenc}
\fi

\usepackage{graphicx}%
\usepackage{bm}%
\graphicspath{{fig/}}

\renewcommand{\selectlanguage}[1]{}

\newcommand{\bx}{\bm{x}}%
\newcommand{\bu}{\bm{u}}%
\newcommand{\br}{\bm{r}}%
\newcommand{\bb}{\bm{b}}%
\newcommand{\Win}{\mathbf{W}_{\mathrm{in}}}
\newcommand{\Wout}{\mathbf{W}_{\mathrm{out}}}
\newcommand{\Wcl}{\mathbf{W}_{\mathrm{cl}}}
\newcommand{\bA}{\mathbf{A}}%
\newcommand{\bW}{\mathbf{W}}%

\begin{document}

\title{Reservoir computing with fast--slow separation for robustly reconstructing bifurcations}

\author{Satoshi Oishi}
\affiliation{
Graduate School of Information Science and Technology, The University of Osaka,
1-5 Yamadaoka, Suita, Osaka 565-0871, Japan}
\author{Hideyuki Suzuki}
\author{Sho Shirasaka}
\affiliation{
Graduate School of Information Science and Technology, The University of Osaka,
1-5 Yamadaoka, Suita, Osaka 565-0871, Japan}
\affiliation{
International Research Center for Neurointelligence, The University of Tokyo,
7-3-1 Hongo, Bunkyo-ku, Tokyo 113-0033, Japan}

\date{\today}

\begin{abstract}
We propose an approach to robustly reproducing an unknown parametrized family of dynamical systems and its bifurcations, from only a few time series. Data-driven predictors such as reservoir computing can reproduce such families, but they are known to produce spurious bifurcations at unseen parameter values. We suppress these spurious bifurcations by reproducing the target dynamics on a strongly (normally) attracting submanifold of the representation space. This leads to robust reproduction of the family and its bifurcations. We demonstrate the approach on the route to chaos of the Lorenz system, including the pitchfork bifurcation and the homoclinic explosion, and on the bifurcation structure of the R\"ossler system, where spiral and screw attractors appear.
\end{abstract}

\maketitle

\begin{quotation}
In many real-world systems, such as ecological, climate, and physiological systems, a small change in a system parameter can lead to a sudden change in behavior. It is important to predict in advance when such a change occurs and what happens. In practice, the governing equations are often unknown, and only time series measured at a few parameter values are available. One can predict the behavior at unseen parameter values by combining data-driven predictors, but predictors with many degrees of freedom tend to produce fake changes that do not arise in the original system. To suppress these fake changes, we develop an approach that reproduces the dynamics of the system on a low-dimensional attracting structure inside the predictor. As a result, we robustly reproduce the route to chaos from only a few time series measured before chaos appears.
\end{quotation}

\section{Introduction}
\label{sec:intro}

In various systems ranging from cardiac to climate systems, a small change in the system parameters can lead to qualitatively different behavior \cite{Glass1988-ki, Scheffer2009-oq, Hastings2018-br, Feudel2018-qj}. Such a qualitative change can be understood as a \textit{bifurcation}, and bifurcation theory describes how the invariant sets of the system (e.g., equilibria, periodic orbits, and chaotic attractors) appear, disappear, or change their stability. By modeling a phenomenon as a parametrized family of dynamical systems, we can understand and predict how the phenomenon behaves for each parameter value. In recent years, the mechanisms of abrupt changes in a system, known as tipping, have been classified and are well understood \cite{Ashwin2012-pz, Hastings2018-br, Feudel2018-qj}. Tipping is caused not only by a bifurcation (B-tipping) but also by other mechanisms, such as noise (N-tipping) and a rapid change in a parameter (R-tipping) \cite{Ashwin2012-pz}. Data-driven methods for the prediction and early warning of tipping have also been widely studied \cite{Scheffer2009-oq, Feudel2018-qj}.

Data-driven prediction of bifurcations has been studied since the 1980s \cite{Casdagli1989-kt}. Many studies aim to reproduce the parametrized family and predict its bifurcations from time series observed at several parameter values. We classify these studies into the following four types.

\textit{(i) Parameter as input.} The predictor takes both the observed time series and the bifurcation parameter as inputs. After training, one can reproduce the family, including the systems at unseen parameter values, by changing the value of the input parameter. In a pioneering work, Casdagli built a radial basis function predictor with the parameter as an input and reconstructed a bifurcation diagram \cite{Casdagli1989-kt}. The same type of method has also been used with polynomial reconstruction of vector fields \cite{Le-Sceller1996-nh}, ensembles of radial basis function regression models \cite{Langer2004-sb}, sparse identification of nonlinear dynamics (SINDy) \cite{Brunton2016-gc, Nicolaou2023-zx}, neural ordinary differential equations \cite{van-Tegelen2025-fg}, and extreme learning machines (ELMs) \cite{Tadokoro2024-rq}. It is also widely used in reservoir computing (RC) \cite{Jaeger2001-fj, Maass2002-me, Lukosevicius2009-vt} with an input channel for the parameter \cite{Kim2021-zg, Kong2021-zm, Patel2021-pn, Roy2022-ju, Luo2024-bi, Panahi2024-fu}, which Kong \textit{et al.} termed parameter-aware RC \cite{Kong2021-zm}. When the parameter is unknown, its value has been inferred from the time series \cite{Panahi2026-mg} or replaced by a function of time \cite{Patel2023-dj}.

\textit{(ii) Variation in weight space.} Predictors are trained only on the time series at several parameter values, without the bifurcation parameter as an input. One can then reproduce the family by varying the internal weights of the predictors. This type assumes that the predictors acquire and represent internally something equivalent to the bifurcation parameter \cite{Tokunaga1994-zi, Itoh2017-om}. Tokunaga \textit{et al.} trained a multilayer perceptron at each parameter value, applied principal component analysis to the weights, and proposed to reconstruct the bifurcation diagram by varying the weights along the leading principal components \cite{Tokunaga1994-zi}. The same type of method has also been used with three-layer neural networks \cite{Bagarinao1998-se}, nonlinear autoregressive polynomial models \cite{Bagarinao1999-pk}, and ELMs \cite{Itoh2017-om, Itoh2019-vy, Itoh2020-dj, Itoh2021-ad}. Recently, Chen and Inubushi showed that bifurcations can be predicted in RC by combining the trained readouts linearly \cite{Chen2026-mr}.

\textit{(iii) Combination of predictors.} One can reproduce the family by a linear combination of predictors trained on the time series at several parameter values. Suppose that the family is affine in its parameters (e.g., the H\'enon map, the Lorenz system, and the R\"ossler system). The family should then be reproduced by an affine combination of the maps or vector fields estimated at the individual parameter values. Bagarinao \textit{et al.} reconstructed bifurcation diagrams by an affine combination of three-layer neural networks \cite{Bagarinao1999-ny}, and Itoh and Adachi implemented this method with ELMs \cite{Itoh2018-gv}. For a continuous-time system, most predictors reproduce the time-$\Delta t$ map of the vector field, not the vector field itself. Even when the vector field is affine in the parameters, this map depends on them nonlinearly \cite{Bagarinao1999-ny, Tadokoro2024-rq}. Nevertheless, the affine combination can reproduce qualitatively the same family, provided that the parameter values are not too far apart and $\Delta t$ is sufficiently small \cite{Bagarinao1999-ny, Tadokoro2024-rq, Chen2026-mr}.

\textit{(iv) Perturbation of a trained predictor.} After a predictor is trained on the time series at a single parameter value, one can examine the bifurcations induced by a perturbation of the predictor. Hara and Kokubu trained an RC on the logistic map and obtained a logistic-like bifurcation diagram by scaling the connection matrix or the trained output layer \cite{Hara2024-io}. Related studies in RC scaled the connection matrix \cite{Kabayama2025-mq}, varied the delay of the reservoir \cite{Goldmann2022-tt}, or varied the strength of the noise added to the closed loop \cite{Akashi2026-bb}.

In every type, the family can be reproduced only if the predictor reproduces the dynamical system faithfully at the parameter values where the time series were observed, which we call the \textit{training parameter values}. Predictors are therefore tuned carefully so that they reproduce the system faithfully at these values \cite{Kong2021-zm}. Even so, predictors of every kind often fail to reproduce the family away from the training parameter values and produce spurious dynamics \cite{Kong2021-zm, Patel2023-dj, Tadokoro2024-rq, van-Tegelen2025-fg}. Kong \textit{et al.} attributed such spurious dynamics in RC to the dimension of the representation space, which is much larger than that of the target system \cite{Kong2021-zm}. We also frequently observed that a combination of standard RCs does not reproduce the family faithfully [Appendix~\ref{app:lorenz}; see also Fig.~\ref{fig:rossler}(c)]. This suggests that the target system is reproduced on a submanifold of the representation space that is not strongly stable in the directions transversal to it, and that spurious bifurcations occur in these directions.

To address this difficulty, we propose an approach that reproduces the target dynamics on a (normally) attracting submanifold of the representation space and thus suppresses the spurious bifurcations that occur in the directions transversal to the submanifold. The approach applies the task-agnostic design of RC recently proposed by Oishi \textit{et al.}, which reconstructs the target submanifold in a normally attracting submanifold before training \cite{Oishi2026-fz}. We introduce two methods of reproducing bifurcations with RCs using this design, and show that they reconstruct various bifurcation structures such as the route to chaos of the Lorenz system, the parameter plane of the R\"ossler system with its Zero-Hopf point, and local bifurcations under partial observation.

This paper is organized as follows. Section~\ref{sec:rc} briefly introduces the notation and the operation of RC used in this paper, and the task-agnostic design of RC by Oishi \textit{et al.} Section~\ref{sec:methods} describes the idea of the proposed approach and introduces two methods that achieve robust reproduction of the family. One, of type (iii) above, is a simple affine combination of closed-loop RCs. The other, of type (iv), applies when time series are available at only one parameter value and reproduces a route to chaos by following how training perturbs the RC. Section~\ref{sec:results} shows the results of reproducing complex routes to chaos for the Lorenz system, the R\"ossler system, and the Lorenz system under partial observation. Section~\ref{sec:discussion} discusses the limitations of the methods.

\section{Reservoir computing and its design}
\label{sec:rc}

This section describes how a standard RC works and introduces the input-layer design that makes the reproduction of dynamical systems robust \cite{Oishi2026-fz, Oishi2026-as}.

Consider a target system defined by a vector field on a manifold $M$, and let $\phi_{\Delta t}$ denote the time-$\Delta t$ map of its flow. We observe a trajectory $\bx_{n+1} = \phi_{\Delta t}(\bx_n)$ through an observation map $h: M \to \mathbb{R}^D$ and obtain the time series $\bu_n = h(\bx_n)$. An RC takes this time series as input and updates its state $\br_n \in \mathbb{R}^N$ by
\begin{equation}
\br_{n+1} = \tanh\big(\bA \br_n + \Win \bu_n + \bb\big)
\label{eq:reservoir}
\end{equation}
\cite{Jaeger2001-fj}, where $\bA \in \mathbb{R}^{N \times N}$ is the reservoir transition matrix, $\Win  \in \mathbb{R}^{N \times D}$ is the input layer, and $\bb \in \mathbb{R}^{N}$ is the bias. In a standard RC, $\bA$, $\Win$, and $\bb$ are generated randomly and then fixed, and the spectral radius $\varrho_{\bA}$ of $\bA$ is typically set to a value less than one. Under suitable conditions, the state of a reservoir driven by Eq.~(\ref{eq:reservoir}) becomes independent of its initial state after a sufficiently long period, which is called the warmup \cite{Jaeger2001-fj}. The state is then expected to be asymptotically a function of the state of the target system, that is, $\br_n - \Phi(\bx_n) \to 0$ as $n \to \infty$ for some function $\Phi$ (generalized synchronization) \cite{Rulkov1995-tq, Kocarev1996-mt, Lu2018-vk}. Moreover, $\Phi$ is expected to be an embedding on a compact submanifold $S \subset M$ that contains the trajectories or the flow to be reproduced \cite{Hart2020-kx, Grigoryeva2021-mg, Grigoryeva2023-cw}.

Only the readout $\Wout$ is trained, by linear regression, so that $\Wout \br_n$ predicts the next observation $\bu_n$. After training, we feed the prediction $\Wout \br_n$ back in place of the observation $\bu_n$, so that the RC becomes an autonomous dynamical system,
\begin{equation}
\begin{split}
\br_{n+1} = \psi(\br_n) &:= \tanh\big(\bA \br_n + \Win \Wout \br_n + \bb\big) \\
&= \tanh\big(\Wcl\, \br_n + \bb\big),
\end{split}
\label{eq:closedloop}
\end{equation}
where we call $\Wcl := \bA + \Win \Wout$ the closed-loop matrix.

If $\Phi$ is a conjugacy between the time-$\Delta t$ map of the target system on $S$ and the closed-loop RC on the image $\Phi(S)$, that is, if
\begin{equation}
\psi \circ \Phi = \Phi \circ \phi_{\Delta t}
\label{eq:conjugacy}
\end{equation}
holds, we may say that the closed-loop RC $\psi$ reproduces a dynamical system essentially equivalent to the target system \cite{Hart2020-kx, Hara2024-io, Hara2026-jf}. At present, however, no concrete procedure is known for obtaining a readout that satisfies Eq.~(\ref{eq:conjugacy}). In addition, the dimension $N$ of the reservoir is in practice often much larger than the dimension of the target submanifold $S$, and the transverse stability of $\Phi(S)$ is not guaranteed in the closed-loop RC. When $\Phi(S)$ is transversally unstable, the closed-loop RC generates spurious trajectories that do not reflect the target system \cite{Lu2018-vk, Oishi2026-fz}.

Oishi \textit{et al.} reported that this instability is related to excess spurious slow eigenvalues of the closed-loop matrix $\Wcl$, and proposed an input-layer design that prevents the emergence of such eigenvalues \cite{Oishi2026-fz}. Here, we call this design \textit{anchoring}, whereas we call the standard, randomly generated input layer the \textit{random $\Win$}. In anchoring, we construct the columns of the input layer $\Win$ from a $D'$-dimensional invariant subspace $V$ of the reservoir transition matrix $\bA$. This design anchors $N - D'$ eigenvalues of $\Wcl$ at those of $\bA$, regardless of the trained $\Wout$, so that training can shift only the $D'$ eigenvalues associated with $V$ [see also Figs.~\ref{fig:lorenz-m2}(c) and \ref{fig:lorenz-m2}(d) in Sec.~\ref{sec:lorenz} and Theorem 1 \cite{Oishi2026-fz}]. For a small $\varrho_{\bA}$, the $D'$ shifted eigenvalues can become slow through training, whereas the other eigenvalues remain fast. With this fast--slow separation, the closed-loop RC has been shown to have a $D'$-dimensional slow submanifold in the reservoir space that is strongly attracting in the directions transversal to it \cite{Oishi2026-fz}. Reconstructing the target submanifold $S$ in this attracting submanifold makes the reproduction of dynamical systems robust \cite{Oishi2026-fz}. It has also been shown that the slow submanifold satisfies normal hyperbolicity when the fast--slow gap is sufficiently large. A normally hyperbolic invariant manifold persists under a sufficiently small $C^1$ perturbation of the dynamical system \cite{Fenichel1971-rk, Hirsch1977-ry, Kuehn2015-pl}. The normally hyperbolic submanifold is therefore preserved under a small change of the system, and no bifurcation occurs in the directions transversal to it. We thus expect that the spurious bifurcations are suppressed as long as the slow submanifold remains normally hyperbolic while the parameter is varied.

Under partial observation, that is, when the observation map $h$ does not give all the variables of the target system, anchoring alone often fails to reproduce the system \cite{Oishi2026-as}. If $\varrho_{\bA}$ is set to a small value for the fast--slow separation, the RC cannot retain the observation history needed to unfold the observed data, and $S$ cannot be reconstructed in the intended submanifold. \textit{Slow-spectrum preshaping}, hereafter \textit{preshaping}, introduces a few slow eigenvalues, of modulus one or close to one, into the reservoir transition matrix $\bA$, and the input layer $\Win$ is then constructed from an invariant subspace $V$ that contains their eigenvectors \cite{Oishi2026-as}. The slow modes associated with these eigenvalues retain a memory of past inputs and unfold the observation history in the slow submanifold, in the same way as a delay-coordinate embedding, so that $S$ can be reconstructed there.

\section{Robustly reproducing bifurcations}
\label{sec:methods}

\subsection{Problem formulation}
\label{sec:problem}

We first formulate the problem of reproducing a parametrized family of dynamical systems from time series. Let $\mathfrak{X}(M)$ denote the set of all smooth vector fields on a manifold $M$. A parametrized family of vector fields $\{X_\theta\}_{\theta \in \Theta}$ is given by a map
\begin{equation}
P: \Theta \to \mathfrak{X}(M), \qquad \theta \mapsto X_\theta
\label{eq:family}
\end{equation}
that assigns a vector field to each point $\theta$ of a parameter space $\Theta \subset \mathbb{R}^m$. In this paper we assume that $P$ is affine. That is, for $K = m + 1$ affinely independent parameter values $\theta_1, \dots, \theta_K$, every $\theta \in \Theta$ satisfies
\begin{equation}
X_\theta = \sum_{k=1}^{K} w_k\, X_{\theta_k} ,
\label{eq:affine-field}
\end{equation}
where the weights $w_k$ are determined by $\theta = \sum_k w_k\, \theta_k$ and $\sum_k w_k = 1$. Once accurate reproductions $\hat X_{\theta_k}$ of the vector fields at the $K$ parameter values are obtained, their affine combination
\begin{equation}
\hat X_\theta = \sum_{k=1}^{K} w_k\, \hat X_{\theta_k}
\label{eq:affine-field-hat}
\end{equation}
can reproduce the whole family.

In practice, however, we observe not the vector field itself but time series of a few trajectories sampled at an interval $\Delta t$, and most data-driven predictors reproduce the time-$\Delta t$ map $\phi_{\Delta t, \theta}$ rather than the vector field. For each of the $K$ parameter values, we are given a time series $\{\bu_{n, \theta_k}\}$, which is observed through $h$ on a trajectory $\{\bx_{n, \theta_k}\}$ generated by $\phi_{\Delta t, \theta_k}$. The goal is to reproduce the family $\{\phi_{\Delta t, \theta}\}_{\theta \in \Theta}$, including the maps at unseen parameter values. Bagarinao \textit{et al.} showed that the affine combination
\begin{equation}
\hat \phi_{\Delta t, \theta} = \sum_{k=1}^{K} w_k\, \hat \phi_{\Delta t, \theta_k}
\label{eq:affine-predictor}
\end{equation}
of the predictors $\hat\phi_{\Delta t, \theta_k}$ trained on the individual time series reproduces the target family qualitatively \cite{Bagarinao1999-ny}.

The time-$\Delta t$ map $\phi_{\Delta t, \theta}$ does not depend linearly on the vector field $X_\theta$, so the relation corresponding to Eq.~(\ref{eq:affine-field}) does not hold exactly for time-$\Delta t$ maps \cite{Bagarinao1999-ny}. Because $\phi_{\Delta t, \theta}(\bx) = \bx + \Delta t\, X_\theta(\bx) + O(\Delta t^2)$, however, the same weights $w_k$ as in Eq.~(\ref{eq:affine-field}) give
\begin{equation}
\sum_{k=1}^{K} w_k\, \phi_{\Delta t, \theta_k} = \phi_{\Delta t, \theta} + O(\Delta t^2) .
\label{eq:affine-map}
\end{equation}
In other words, the affine combination of time-$\Delta t$ maps gives the time-$\Delta t$ map of the combined vector field, with an error of second order in $\Delta t$. We assume in this paper that $\Delta t$ is small enough for this error not to change the qualitative structure of the family.

\subsection{Bifurcation reproduction on a persistent slow submanifold}
\label{sec:idea}

In this subsection, we describe how to reproduce the target family robustly by suppressing spurious bifurcations. In a method that reproduces a dynamical system through lifting to a high-dimensional space, such as a standard RC with the random $\Win$, spurious bifurcations can arise from the excess dimensions \cite{Kong2021-zm}. As described in Sec.~\ref{sec:rc}, with the anchoring $\Win$, the closed-loop RC has a strongly attracting slow submanifold, and the target submanifold $S$ is reconstructed in it. According to Fenichel theory \cite{Fenichel1971-rk, Hirsch1977-ry, Kuehn2015-pl}, as long as the slow submanifold remains normally hyperbolic while the parameter is varied, no spurious bifurcation occurs in the directions transversal to it, and bifurcations can occur only on the slow submanifold. Based on this idea, we introduce two methods that aim to suppress spurious bifurcations by reproducing the target family on this normally attracting submanifold.

\subsubsection{Method 1: affine combination of closed-loop RCs}
\label{sec:method1}

The first method follows Bagarinao \textit{et al.} \cite{Bagarinao1999-ny} and takes an affine combination of the closed-loop RCs trained on the individual time series.

We fix the reservoir transition matrix $\bA$, the input layer $\Win$, and the bias $\bb$, and train a readout $\bW_{\mathrm{out}, \theta_k}$ on each of the $K$ time series $\{\bu_{n, \theta_k}\}$ (Sec.~\ref{sec:rc}). This gives $K$ closed-loop maps
\begin{equation}
\psi_{\theta_k}(\br) = \tanh\big(\bW_{\mathrm{cl}, \theta_k}\, \br + \bb\big)
\label{eq:closedloop-k}
\end{equation}
on the same reservoir space $\mathbb{R}^N$, where $\bW_{\mathrm{cl}, \theta_k} := \bA + \Win \bW_{\mathrm{out}, \theta_k}$.

An affine combination of the trained closed-loop RCs,
\begin{equation}
\psi_{\hat\theta}(\br) = \sum_{k=1}^{K} w_k\, \psi_{\theta_k}(\br), \qquad \hat{\bu} = \sum_{k=1}^{K} w_k\, \bW_{\mathrm{out}, \theta_k}\, \br ,
\label{eq:method1}
\end{equation}
gives the dynamical systems at unseen parameter values by interpolation and extrapolation. Here the weights $w_k$ satisfy $\sum_k w_k = 1$, and the second equation is the parametrized readout, which maps the reservoir state $\br$ to the output $\hat{\bu}$ in the observation space. Although $\theta$ cannot be observed in a realistic situation, we introduce $\hat\theta = \sum_k w_k\, \theta_k$ for convenience and compare $\psi_{\hat\theta}$ with the target system. The map $\psi_{\hat\theta}$ is expected to reproduce the target system at $\theta = \hat\theta$, but the error in Eq.~(\ref{eq:affine-map}) and the training error can shift its bifurcation points.

In this method, all the RCs share the same $\bA$, $\Win$, and $\bb$. Under the design of Sec.~\ref{sec:rc}, these RCs are therefore expected to reproduce their respective target dynamics on slow submanifolds that lie close to each other. Sweeping the weights $w_k$ in Eq.~(\ref{eq:method1}) should then change the dynamics on the slow submanifold while preserving its transverse stability.

\subsubsection{Method 2: tracing a route to chaos as training perturbs the reservoir}
\label{sec:method2}

Method 2 applies when time series are available at only one parameter value. Following Hara and Kokubu \cite{Hara2024-io}, we multiply the trained readout $\Wout$ by a gain $\varepsilon$ and construct the family of closed-loop RCs
\begin{equation}
\psi_\varepsilon(\br) := \tanh\big(\bW_{\mathrm{cl}, \varepsilon}\, \br + \bb\big),
\label{eq:method2}
\end{equation}
where $\bW_{\mathrm{cl}, \varepsilon} := \bA + \varepsilon\, \Win \Wout$.
At $\varepsilon = 0$, $\bW_{\mathrm{cl}, 0} = \bA$ and $\psi_0$ is the input-free RC. At $\varepsilon = 1$, $\psi_1$ is the trained closed-loop RC. Increasing $\varepsilon$ thus connects the input-free RC, whose state converges to a stable fixed point, to the trained closed-loop RC, which reproduces the target dynamics. Hara and Kokubu used a standard RC with a random input layer. We instead construct the input layer by anchoring, so that only the $D'$ eigenvalues of $\bW_{\mathrm{cl}, \varepsilon}$ associated with $V$ are shifted as $\varepsilon$ is varied [Figs.~\ref{fig:lorenz-m2}(c) and \ref{fig:lorenz-m2}(d)]. In this method as well, we aim to reproduce a route to chaos on the slow submanifold.

\section{Results}
\label{sec:results}

\subsection{Lorenz system: the route to chaos from pre-chaotic time series}
\label{sec:lorenz}

\begin{figure*}
\includegraphics[width=0.82\linewidth]{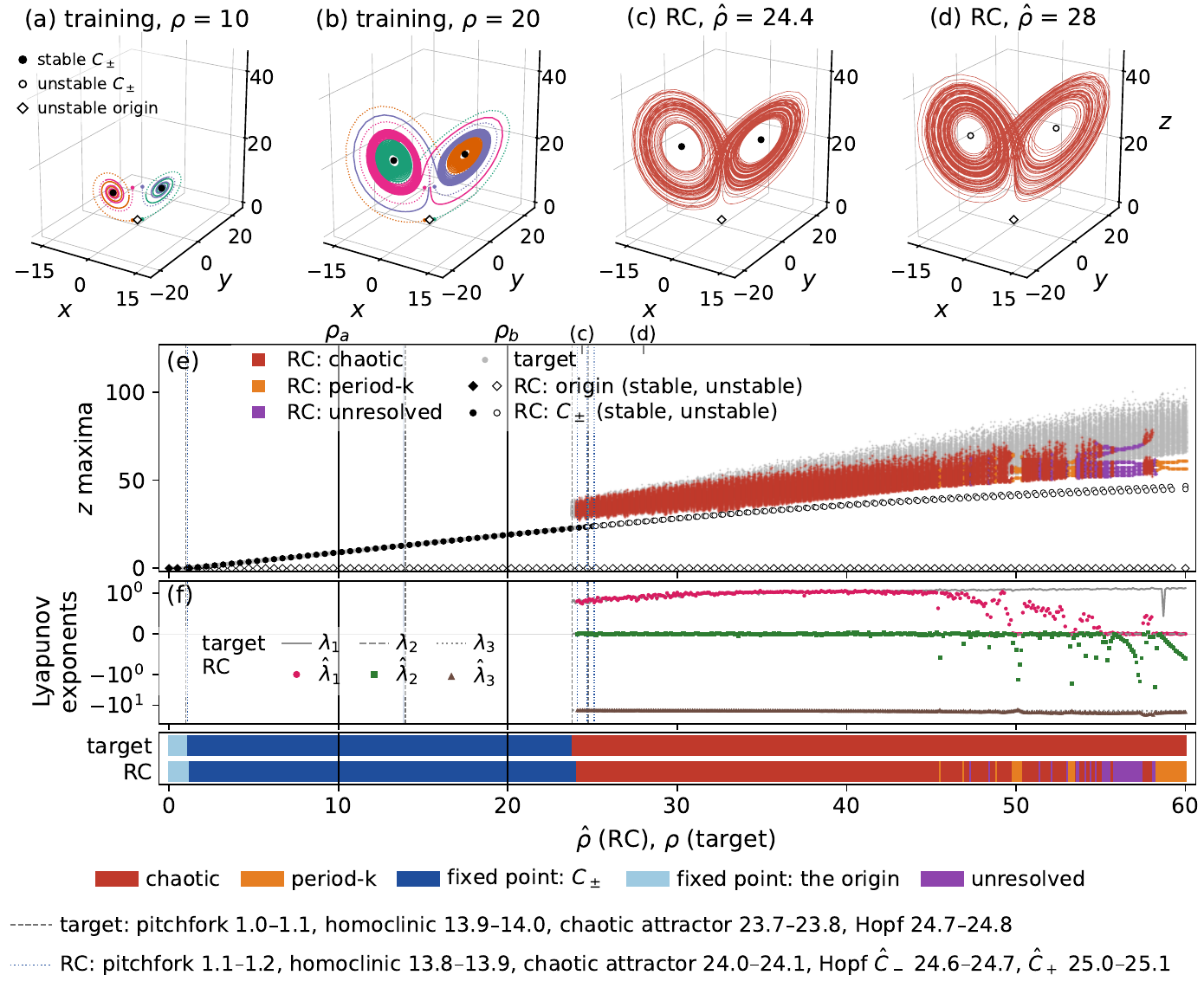}
\caption{\label{fig:lorenz-m1}Route to chaos of the Lorenz system reproduced by Method 1. (a), (b) Training data at $\rho_a = 10$ and $\rho_b = 20$: trajectories of the target system from four initial conditions (dotted, warmup; solid, used for training), which converge to the stable equilibria $C_\pm$. (c), (d) Trajectories of the combined closed-loop RC at $\hat\rho = 24.4$, where a chaotic attractor coexists with the stable fixed points $\hat C_\pm$, and at $\hat\rho = 28$, where $\hat C_\pm$ are unstable. (e) Local maxima of $z$ on the attracting sets of the RC (colored squares) and of the target system (gray dots), with $\hat\rho$ and $\rho$ varied from 0 to 60 in steps of 0.1. In (a)--(e), circles show $C_\pm$ or $\hat C_\pm$ and diamonds show the origin or the RC's fixed point that corresponds to it (filled, stable; open, unstable). (f) Lyapunov exponents of the target system (gray lines) and of the RC (colored markers); the horizontal colored bars below give the type of attracting set. Vertical lines mark the training parameter values (solid) and the bifurcations of the target system (dashed) and of the RC (dotted), whose positions are listed at the bottom; those of the target system were calculated by the same procedure as for the RC (Appendix~\ref{app:lorenz}). Points labeled ``unresolved'' could not be assigned to any type of attracting set (Appendix~\ref{app:common}).}
\end{figure*}

In this section we test the proposed approach on the well-known route to chaos of the Lorenz system. The target system is the Lorenz system \cite{Lorenz1963-ci}
\begin{equation}
\dot x = \sigma (y - x), \qquad \dot y = x(\rho - z) - y, \qquad \dot z = xy - \beta z ,
\label{eq:lorenz}
\end{equation}
whose vector field is affine in the three parameters $\rho$, $\sigma$, and $\beta$. We fix $\sigma = 10$ and $\beta = 8/3$ and vary $\rho$.

As $\rho$ increases, the Lorenz system reaches chaos by the following route \cite{Sparrow1982-tw}. At $\rho = 1$, the origin loses stability through a pitchfork bifurcation, and a pair of stable equilibria $C_\pm$ appears. In the homoclinic explosion at $\rho \approx 13.926$, an unstable chaotic invariant set appears, and it becomes a chaotic attractor at $\rho \approx 24.06$. At $\rho \approx 24.74$, $C_\pm$ lose stability through a subcritical Hopf bifurcation. We ask whether this route can be reproduced.

We used time series at two training parameter values, $\rho_a = 10$ and $\rho_b = 20$ (details of the setup are given in Appendices~\ref{app:common} and \ref{app:lorenz}). At both values, the training time series consist only of transients that converge to the stable equilibria $C_\pm$ and contain no chaotic trajectory [Figs.~\ref{fig:lorenz-m1}(a) and \ref{fig:lorenz-m1}(b)]. Earlier studies have also used the same task, the prediction of the chaotic attractor of the Lorenz system from time series taken before the attractor appears \cite{Kim2021-zg, Patel2023-dj, Tadokoro2024-rq, van-Tegelen2025-fg, Chen2026-mr}.

For Method 1, we combined the closed-loop RCs trained at these two values according to Eq.~(\ref{eq:method1}) as
\begin{equation}
\begin{split}
\psi_{\hat\rho}(\br) &= \frac{\rho_b - \hat\rho}{\rho_b - \rho_a}\, \psi_{\rho_a}(\br) + \frac{\hat\rho - \rho_a}{\rho_b - \rho_a}\, \psi_{\rho_b}(\br), \\
\hat{\bu} &= \frac{\rho_b - \hat\rho}{\rho_b - \rho_a}\, \bW_{\mathrm{out}, \rho_a}\, \br + \frac{\hat\rho - \rho_a}{\rho_b - \rho_a}\, \bW_{\mathrm{out}, \rho_b}\, \br .
\end{split}
\label{eq:lorenz-combination}
\end{equation}
Here $\hat\rho$ denotes the parameter of the combined closed-loop RC, which corresponds to $\rho$ of the Lorenz system (Sec.~\ref{sec:method1}). At each $\hat\rho$, we ran this RC from several initial states to find its attracting sets (Appendix~\ref{app:common}).

Method 1 reproduced the route of the Lorenz system in the same order as in the target system (Fig.~\ref{fig:lorenz-m1}). As $\hat\rho$ increased, the RC's fixed point that corresponds to the origin underwent a pitchfork bifurcation, and a pair of fixed points $\hat C_\pm$ corresponding to $C_\pm$ appeared. Next, the homoclinic explosion was detected by the separatrix method \cite{Sparrow1982-tw} (Appendix~\ref{app:lorenz}). The chaotic attractor appeared while $\hat C_\pm$ were still stable [Fig.~\ref{fig:lorenz-m1}(c)], and $\hat C_\pm$ finally lost stability through subcritical discrete-time Hopf (Neimark--Sacker) bifurcations \cite{Kuznetsov2004-pg} [Fig.~\ref{fig:lorenz-m1}(d)]. The positions of all these bifurcations and the Lyapunov exponents of the chaotic attractor were close to those of the target system [Figs.~\ref{fig:lorenz-m1}(e) and \ref{fig:lorenz-m1}(f)]. The proposed approach thus predicted the route to chaos of the Lorenz system from time series taken before the chaotic attractor appears.

\begin{figure}
\includegraphics[width=\linewidth,height=0.73\textheight,keepaspectratio]{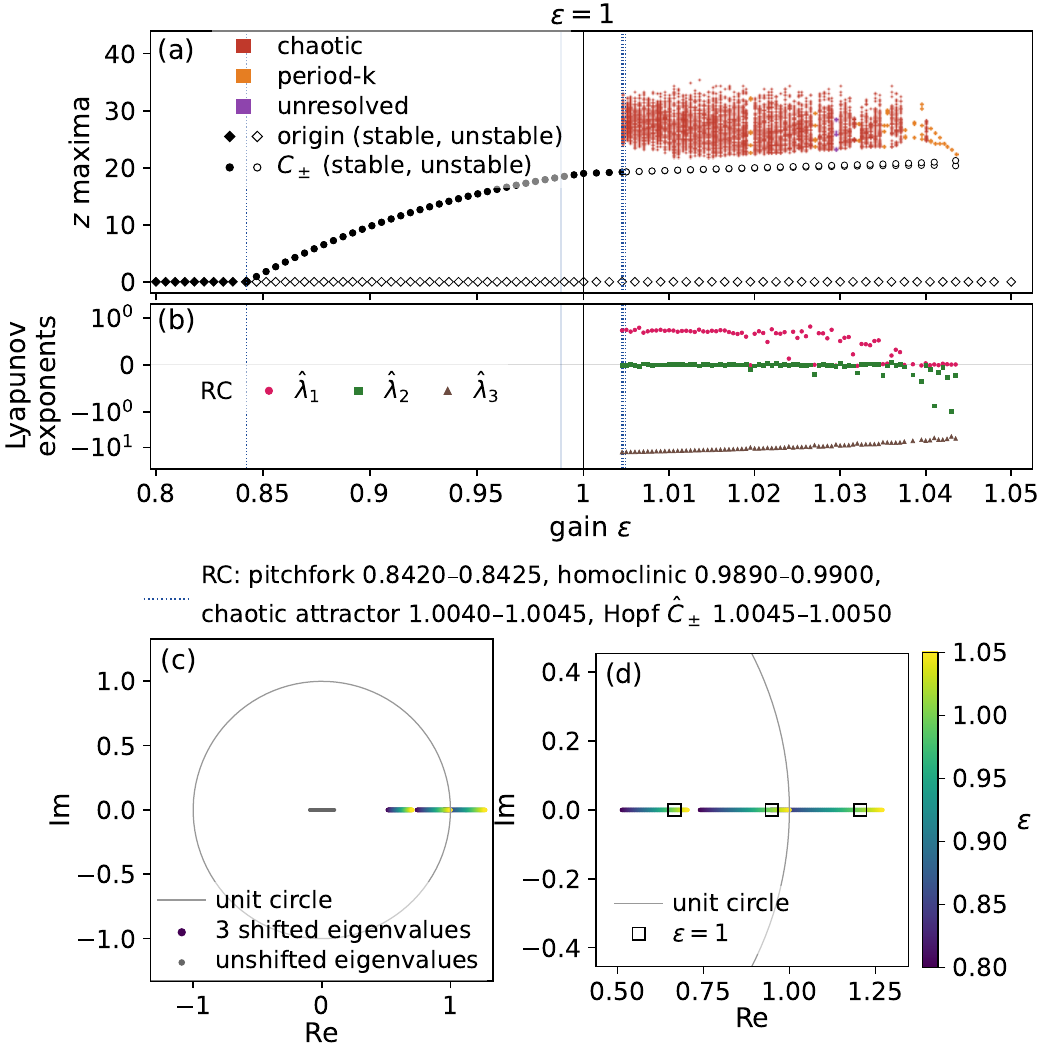}
\caption{\label{fig:lorenz-m2}Route to chaos reproduced by Method 2. (a), (b) Local maxima of $z$ and Lyapunov exponents of the RC as functions of the gain $\varepsilon$, in the same format as Figs.~\ref{fig:lorenz-m1}(e) and \ref{fig:lorenz-m1}(f). The solid vertical line marks the trained RC ($\varepsilon = 1$). The horizontal axis is stretched for $\varepsilon > 1$. (c) Eigenvalues of the closed-loop matrix $\bW_{\mathrm{cl}, \varepsilon}$: 297 eigenvalues stay near the origin for all $\varepsilon$ (gray), and only the three on the positive real axis are shifted (colored by $\varepsilon$). (d) Enlargement of the three shifted eigenvalues.}
\end{figure}

In contrast, Method 1 with the random $\Win$ did not always reproduce such a route. We replaced only the input layer of the RC of Fig.~\ref{fig:lorenz-m1} with the random $\Win$ (Fig.~\ref{fig:lorenz-random} in Appendix~\ref{app:lorenz}). This RC reproduced the target system at the two training parameter values. When $\hat\rho$ was varied, however, the pitchfork bifurcation did not occur, and the chaotic attractor appeared at smaller $\hat\rho$ than in the target system. A possible cause is that, with the random $\Win$, the image $\Phi(S)$ on which the target system is reproduced is not guaranteed to be strongly attracting in the directions transversal to it (Sec.~\ref{sec:rc}) \cite{Oishi2026-fz}, so that spurious bifurcations in these directions occur as $\hat\rho$ is varied and the route is not reproduced.

The reproduction with the anchoring $\Win$ was also robust to the realization of the RC, that is, to the choice of the randomly generated reservoir transition matrix $\bA$. Of 20 realizations, a chaotic attractor appeared at $\hat\rho = 28$ in 19, and the route was reproduced in all of these 19 (Fig.~\ref{fig:trials} in Appendix~\ref{app:lorenz}). With the random $\Win$, a chaotic attractor appeared at $\hat\rho = 28$ in 15 realizations, but the route was reproduced in only 4 of them.

Extrapolation far from the training parameter values, however, is not necessarily reliable. In the realization shown in Fig.~\ref{fig:lorenz-m1}, the chaotic attractor remained up to $\hat\rho = 45.4$. Beyond that value periodic windows appeared, and only periodic orbits remained for $\hat\rho \ge 58.3$. The Lorenz system also has periodic windows at $99.524 < \rho < 100.795$ and $145 < \rho < 166$, and a final one above $\rho \approx 214.364$ \cite{Sparrow1982-tw}. From the present results we cannot judge whether the RC captured these windows at smaller $\hat\rho$. This behavior also depended on the realization. As $\hat\rho$ increased further, the chaotic attractor disappeared in all 19 realizations in which the route was reproduced. Periodic orbits then appeared in only some of them, while in others the trajectories converged to a fixed point or diverged (Fig.~\ref{fig:trials} in Appendix~\ref{app:lorenz}).

For Method 2, we used a single closed-loop RC trained on the time series at $\rho = 20$ [Fig.~\ref{fig:lorenz-m1}(b)] and varied the gain $\varepsilon$ from 0.8 to 1.05. As $\varepsilon$ increases, only the three eigenvalues of $\bW_{\mathrm{cl}, \varepsilon}$ chosen by anchoring are shifted, and the others remain equal to the eigenvalues of $\bA$ [Figs.~\ref{fig:lorenz-m2}(c) and \ref{fig:lorenz-m2}(d)]. As these three eigenvalues shifted, the pitchfork bifurcation, the homoclinic explosion, the appearance of the chaotic attractor, and the subcritical discrete Hopf bifurcations of $\hat C_\pm$ occurred in this order [Figs.~\ref{fig:lorenz-m2}(a) and \ref{fig:lorenz-m2}(b)]. These bifurcations occurred in all 20 realizations (Appendix~\ref{app:lorenz}). When $\varepsilon$ was increased further, periodic windows appeared and then the trajectories diverged for $\varepsilon \ge 1.0445$.

Why does a route appear although there is only one training parameter value? The closed-loop RC with gain $\varepsilon$ feeds back $\varepsilon \hat{\bu}$ in place of its own prediction $\hat{\bu}$. This RC is therefore expected to reproduce approximately the map $\bu \mapsto \phi_{\Delta t}(\varepsilon \bu)$, which scales $\bu$ by $\varepsilon$ and then applies the time-$\Delta t$ map of the target system. Because the scaling by $\varepsilon$ is the flow of the Euler vector field $E(\bu) = \bu$ over the time $\ln \varepsilon$, the composed map is close to the time-$\Delta t$ map of the vector field $X + \kappa E$ with $\kappa = \ln \varepsilon / \Delta t$, where $X$ is the vector field of the Lorenz system at $\rho = 20$. The family $X + \kappa E$ has a route with the same sequence of bifurcations as the route obtained by varying $\rho$, and its bifurcation diagram closely resembles the result of Method 2 (Fig.~\ref{fig:euler} in Appendix~\ref{app:lorenz}). This suggests that Method 2 just reproduces the family $X + \kappa E$ approximately. In this sense, Method 2 can generate one candidate for a route to chaos from the time series at a single training parameter value.

\begin{figure*}
\includegraphics[width=\linewidth]{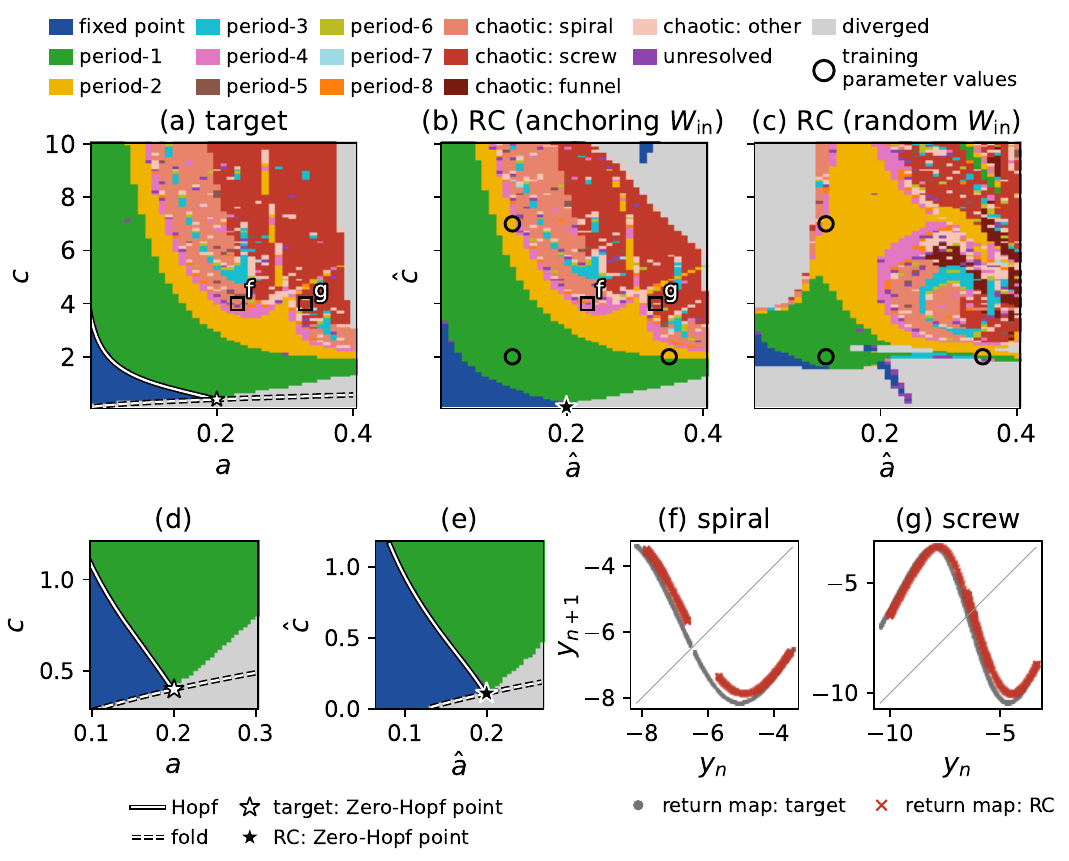}
\caption{\label{fig:rossler}Two-parameter plane $(a, c)$ of the R\"ossler system ($b = 0.2$) reproduced by Method 1. Each cell is colored by the type of attracting set at that parameter value (legend at the top; the types are defined in Appendices~\ref{app:common} and \ref{app:rossler}). (a) Target system. (b) RC with the anchoring $\Win$, as a function of the parameters $(\hat a, \hat c)$ of the combined closed-loop RC. (c) RC with the random $\Win$. Circles in (b) and (c) mark the three training parameter values, where the target system is periodic (see also Fig.~\ref{fig:rossler-data}). (d), (e) Enlargements of (a) and (b) near the Zero-Hopf point. In (a), (d), and (e), solid curves are (discrete) Hopf bifurcations and dashed curves are fold bifurcations. (f), (g) Return maps of successive local minima $y_n$ of $y$ at the parameter values marked by squares in (a) and (b): (f) a spiral attractor at $(0.23, 4)$ and (g) a screw attractor at $(0.33, 4)$.}
\end{figure*}

Method 2 with the random $\Win$ also failed to reproduce the route. In the realization of Fig.~\ref{fig:lorenz-m2}, only fixed points appeared over the whole range of $\varepsilon$, and neither a discrete Hopf bifurcation nor a chaotic attractor was observed. The route was not reproduced in any of the 20 realizations (Fig.~\ref{fig:trials} in Appendix~\ref{app:lorenz}). This suggests that reproducing the target system on an attracting submanifold is effective for reproducing bifurcations in Method 2 as well.

\subsection{R\"ossler system: the two-parameter bifurcation plane from pre-chaotic time series}
\label{sec:rossler}

In this section we test the proposed approach on the bifurcation structure of the $(a, c)$ parameter plane of the R\"ossler system. The target system is the R\"ossler system \cite{Rossler1976-hp}
\begin{equation}
\dot x = -y - z, \qquad \dot y = x + a y, \qquad \dot z = b + z(x - c) ,
\label{eq:rossler}
\end{equation}
whose vector field is affine in the three parameters $a$, $b$, and $c$. We fix $b = 0.2$ and vary $a$ and $c$.

As studied in detail by Barrio \textit{et al.} \cite{Barrio2009-zy}, in the range $0.02 \le a \le 0.40$ and $0.1 \le c \le 10$ of the $(a, c)$ plane at $b = 0.2$ (see also Fig.~\ref{fig:rossler}(a) and Fig.~14 of Ref.~\onlinecite{Barrio2009-zy}), the periodic orbit that appears through a Hopf bifurcation of the equilibrium near the origin undergoes a period-doubling cascade and forms the well-known R\"ossler attractor. A trajectory on this chaotic attractor spirals outward around the equilibrium, rises in the $z$ direction, and returns inward. The attractors are classified by how the trajectories twist when they return inward \cite{Letellier1995-ll} (Appendix~\ref{app:rossler}). The difference appears in the shape of the return map [Figs.~\ref{fig:rossler}(f) and \ref{fig:rossler}(g)]. An attractor is called a \textit{spiral} attractor when the return map has a single extremum, a \textit{screw} attractor when it has two, and a \textit{funnel} attractor when it has three or more \cite{Barrio2009-zy}. In this paper we construct the return map from successive local minima of $y$ along a trajectory (Appendix~\ref{app:rossler}). In addition, this parameter plane has a codimension-two Zero-Hopf point at $(a, c) = (0.2, 0.4)$, where a fold bifurcation and a Hopf bifurcation occur simultaneously \cite{Barrio2009-zy}. We ask whether Method 1 can reproduce this complex structure of the $(a, c)$ plane.

We used time series at three training parameter values, $\theta_1 = (0.12, 2)$, $\theta_2 = (0.35, 2)$, and $\theta_3 = (0.12, 7)$, where $\theta = (a, c)$ (details of the setup are given in Appendices~\ref{app:common} and \ref{app:rossler}). At these values the target system has stable periodic orbits of period 1, period 2, and period 2, respectively (Fig.~\ref{fig:rossler-data} in Appendix~\ref{app:rossler}). We combined the closed-loop RCs trained on the three time series according to Eq.~(\ref{eq:method1}) as
\begin{equation}
\psi_{(\hat a, \hat c)}(\br) = \sum_{k=1}^{3} w_k\, \psi_{\theta_k}(\br), \qquad \hat{\bu} = \sum_{k=1}^{3} w_k\, \bW_{\mathrm{out}, \theta_k}\, \br .
\label{eq:rossler-combination}
\end{equation}
The weights are $w_2 = (\hat a - 0.12)/0.23$, $w_3 = (\hat c - 2)/5$, and $w_1 = 1 - w_2 - w_3$, which are the barycentric coordinates of the parameter $(\hat a, \hat c)$ of the combined closed-loop RC with respect to the triangle spanned by the three training parameter values.

The proposed approach reproduced the bifurcation structure of the $(a, c)$ plane in qualitatively the same form as in the target system [Figs.~\ref{fig:rossler}(a) and \ref{fig:rossler}(b)]. Of the 3900 points of the plane (Table~\ref{tab:settings}), the type of attracting set agreed with that of the target system at 3076 points.

The codimension-two point was reproduced as well [Figs.~\ref{fig:rossler}(d) and \ref{fig:rossler}(e)]. Numerical continuation of the fixed point of the RC showed that the curve of fold bifurcations and the curve of discrete Hopf bifurcations met at $(\hat a, \hat c) = (0.199, 0.112)$ (Appendix~\ref{app:rossler}). This means that the RC also has a Zero-Hopf point, which is shifted by 0.29 in the $c$ direction from that of the target system. The types of chaotic attractors, spiral and screw, were also reproduced well [Figs.~\ref{fig:rossler}(a), \ref{fig:rossler}(b), \ref{fig:rossler}(f), and \ref{fig:rossler}(g)]. The types agreed at 799 of the 814 points where both the target system and the RC had a spiral, screw, or funnel attractor (Appendix~\ref{app:rossler}). The boundary at which the type changes from spiral to screw appeared at roughly the same position. Thus both a local structure, the codimension-two point, and a global structure, the types of chaotic attractors, were obtained from only three time series.

The reproduction was limited, however, in the upper right region of the plane [Fig.~\ref{fig:rossler}(b)], where both $\hat a$ and $\hat c$ are large and far from the training parameter values. Of the 1385 points at which the target system is chaotic, the RC was also chaotic at 968 points, and its trajectories diverged at 251 points.

With the random $\Win$, this structure was not reproduced [Fig.~\ref{fig:rossler}(c) and Appendix~\ref{app:rossler}]. Although the periodic orbits at the three training parameter values were reproduced, the type of attracting set agreed with that of the target system at only 1380 of the 3900 points. As Fig.~\ref{fig:rossler}(c) shows, the global structure of the plane is entirely different from that of the target system.

\subsection{Lorenz system under partial observation: bifurcation prediction from one variable}
\label{sec:partial}

In this section we show how well Method 1 reproduces a parametrized family under partial observation. Even under partial observation, Method 1 should reproduce the target family if the closed-loop RC at each training parameter value reproduces the dynamics of all the variables, in the sense of a (semi-)conjugacy \cite{Hart2020-kx, Hara2024-io, Hara2026-jf}. Reproducing a dynamical system from partially observed time series, however, is difficult in itself. A standard RC requires extensive tuning of the hyperparameters to reproduce the dynamics. In contrast, an RC with preshaping has been shown to reproduce them over a fairly wide range of hyperparameters \cite{Oishi2026-as}. We ask whether Method 1 with this design is effective for reproducing the family under partial observation.

The setup follows Sec.~\ref{sec:lorenz} except for three points. First, of the three variables of the Lorenz system, only $x$ was used as training data. Second, we took the training parameter values $\rho_c = 25$ and $\rho_d = 30$, and at both of them the training time series lie on the chaotic attractor. Third, we applied preshaping to the reservoir transition matrix $\bA$, so that $\bA$ has two slow eigenvalues $e^{\pm i\pi/32}$ of modulus one. The input layer was constructed by anchoring (Appendix~\ref{app:common}). As in Sec.~\ref{sec:lorenz}, we combined the closed-loop RCs trained on the two time series as
\begin{equation}
\begin{split}
\psi_{\hat\rho}(\br) &= \frac{\rho_d - \hat\rho}{\rho_d - \rho_c}\, \psi_{\rho_c}(\br) + \frac{\hat\rho - \rho_c}{\rho_d - \rho_c}\, \psi_{\rho_d}(\br), \\
\hat u &= \frac{\rho_d - \hat\rho}{\rho_d - \rho_c}\, \bW_{\mathrm{out}, \rho_c}\, \br + \frac{\hat\rho - \rho_c}{\rho_d - \rho_c}\, \bW_{\mathrm{out}, \rho_d}\, \br .
\end{split}
\label{eq:partial-combination}
\end{equation}

\begin{figure}
\includegraphics[width=\linewidth]{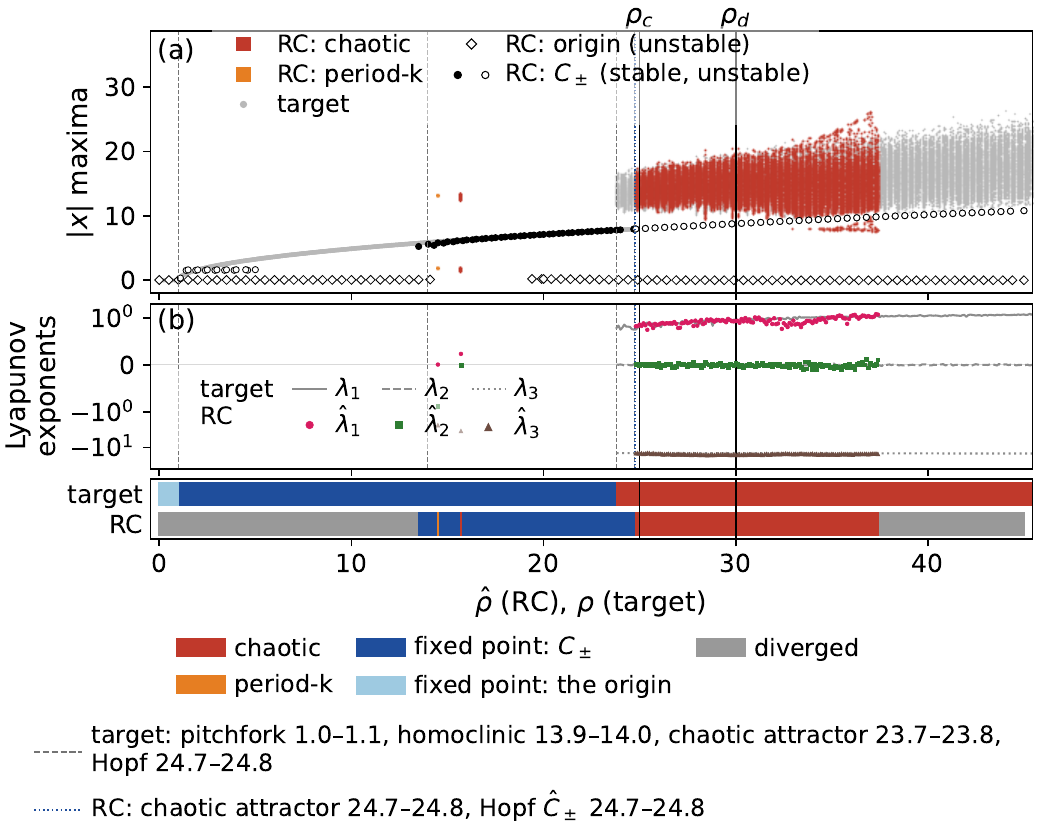}
\caption{\label{fig:partial}Route to chaos of the Lorenz system reproduced by Method 1 under partial observation, where only $x$ is observed. (a) Local maxima of $|x|$ and (b) Lyapunov exponents, in the same format as Figs.~\ref{fig:lorenz-m1}(e) and \ref{fig:lorenz-m1}(f). The training parameter values are $\rho_c = 25$ and $\rho_d = 30$, and $\hat\rho$ is varied from 0 to 45 in steps of 0.1.}
\end{figure}

Method 1 predicted the disappearance of the chaotic attractor and the Hopf bifurcations of $C_\pm$ (Fig.~\ref{fig:partial}). In the realization shown in Fig.~\ref{fig:partial}, the chaotic attractor remained between the two training parameter values and above them. When $\hat\rho$ was decreased from the training parameter values, the chaotic attractor disappeared and the trajectories converged to the fixed points $\hat C_\pm$. The discrete Hopf bifurcations of $\hat C_\pm$ occurred close to the Hopf bifurcation of the target system. In contrast, with a standard RC, which uses the random $\Win$ without preshaping (Appendix~\ref{app:partial}), the chaotic attractor disappeared even between the training parameter values.

Reproduction under partial observation, however, has three limitations. First, it did not succeed for every realization of the RC. Of 20 realizations, 19 were considered to be trained successfully at both training parameter values (4 for the standard RC). Even among these 19, Method 1 reproduced the disappearance of the chaotic attractor and the convergence to the fixed points $\hat C_\pm$, as $\hat\rho$ was decreased, in only 9 (none for the standard RC; Appendix~\ref{app:partial}). Second, success depended on the choice of the training parameter values. Training on time series taken before the chaotic attractor appears was difficult (not shown). Third, regions far from the training parameter values were not reproduced. In the realization shown in Fig.~\ref{fig:partial}, the trajectories diverged for $\hat\rho \le 13.4$ and $\hat\rho \ge 37.5$. The pitchfork bifurcation was reproduced in none of the realizations, and the homoclinic explosion was observed in only two.

\section{Conclusion and Discussion}
\label{sec:discussion}

In this paper we showed that the proposed approach can robustly reproduce, from time series alone, the route to chaos of the Lorenz system and the bifurcation structure of the R\"ossler system, where spiral and screw attractors appear. Method 1 takes a simple affine combination of closed-loop RCs under the assumption that the family is affine in its parameters. In principle, the family should be reproduced whenever the dynamical system is reproduced at each training parameter value. We observed, however, that spurious bifurcations arise from the excess dimensions when a dynamical system is reproduced through lifting to a high-dimensional representation space, as in RC. To address this problem, we reproduced the target dynamics on a normally attracting submanifold of the representation space. This suppressed the spurious bifurcations and made the reproduction of the target family robust. Method 2 obtains a route to chaos by following the root locus (the paths of the shifted eigenvalues) of the closed-loop matrix when time series are available at only one parameter value. It approximately reproduces the family obtained by adding the Euler vector field (Sec.~\ref{sec:lorenz}) and thus provides a candidate for how a chaotic attractor may appear.

The central idea of our approach is to prepare a normally attracting submanifold on which bifurcations can occur, and to reproduce the target family on it. Persistence, an important consequence of normal hyperbolicity, means that a compact normally hyperbolic invariant manifold is preserved under a $C^1$-small perturbation of the system \cite{Fenichel1971-rk, Hirsch1977-ry}. In our setting, when the parameter of a predictor is varied, as long as the submanifold remains normally attracting, no spurious bifurcation occurs in the directions transversal to it. Persistence guarantees only that the slow submanifold is preserved, not that the dynamics on it remain topologically conjugate. Unlike structural stability \cite{Smale1980-tp}, it therefore allows bifurcations to occur on the slow submanifold. We expect that any data-driven predictor that lifts the dynamics to a high-dimensional space can predict bifurcations or tipping robustly by reproducing the target dynamics on a strongly (normally) attracting submanifold of its representation space.

Our approach with RC has three limitations. First, extrapolation far from the training parameter values failed. One cause is that the trajectories were often attracted to spurious fixed points of the closed-loop RC, which arise because the activation function of the RC is bounded. Second, all the target families reported in this paper are affine in their parameters. We tried several families that are nonlinear in their parameters, but extensions of the present methods did not reproduce them (not shown). Third, even when the vector field is affine in the parameters, the RC used here learns the time-$\Delta t$ map, so that quantitative errors due to this discretization appear [see Eq.~(\ref{eq:affine-map})] \cite{Bagarinao1999-ny, Tadokoro2024-rq, Chen2026-mr}. In our results, the positions of the bifurcations deviated quantitatively, but the qualitative properties were reproduced.

\begin{acknowledgments}
This work was supported by JSPS KAKENHI Grant Number \mbox{JP25KJ1714}, JST CREST Grant No.\ \mbox{JPMJCR25R1}, JST ALCA-Next Grant No.\ \mbox{JPMJAN23F2}, JST Moonshot R\&D Grant No.\ \mbox{JPMJMS2021}, and JST PRESTO Grant No.\ \mbox{JPMJPR25K5}.
\end{acknowledgments}

\clearpage

\appendix

\section{Common settings of the numerical experiments}
\label{app:common}

\squeezetable
\begin{table*}
\caption{\label{tab:settings}Settings of the numerical experiments.}
\newcommand{\cellL}{\let\cellcr\\\raggedright\let\\\cellcr}%
\begin{ruledtabular}
\begin{tabular}{p{0.225\textwidth}cp{0.22\textwidth}p{0.22\textwidth}p{0.215\textwidth}}
 & Symbol & \cellL Lorenz system (Sec.~\ref{sec:lorenz}) & \cellL R\"ossler system (Sec.~\ref{sec:rossler}) & \cellL Lorenz system under partial observation (Sec.~\ref{sec:partial}) \\
\hline
Sampling interval & $\Delta t$ & 0.02 & 0.05 & 0.02 \\
Dimension of the reservoir & $N$ & 300 & 300 & 300 \\
Spectral radius of $\bA$ & $\varrho_{\bA}$ & 0.1 & 0.1 & 0.5 (before preshaping) \\
Preshaping & --- & None & None & \cellL Eigenvalue pair $e^{\pm i\pi/32}$ \\
\cellL Dimension of the invariant subspace for the input layer & $D'$ & 3 & 3 & 3 \\
\cellL Input scaling\newline (norm of each column of $\Win$) & $\gamma$ & 0.1 & 0.1 & 1.0 \\ \noalign{\vskip 4pt}
Training parameter values & $\theta_k$ & \cellL Method 1: $\rho_a = 10$, $\rho_b = 20$\newline Method 2: $\rho = 20$ & \cellL $\theta_1 = (0.12, 2)$, $\theta_2 = (0.35, 2)$,\newline $\theta_3 = (0.12, 7)$ & $\rho_c = 25$, $\rho_d = 30$ \\
\cellL Initial conditions of the training time series & --- & \cellL $(1, 1, 0)$, $(-1, -1, 0)$,\newline $(1, 1, 10)$, $(-1, -1, 10)$ & $(0.5, 0, 0)$ & \cellL $(1, 1, 1)$ (the first 400 time units are discarded) \\
Length of the warmup (steps) & $T_{\mathrm{warm}}$ & 50 & 100 & 1000 \\
Length of training (steps) & $T_{\mathrm{train}}$ & \cellL 500 per trajectory, 2000 in total & 6000 & 2000 \\
\cellL Regularization parameter of ridge regression & $\beta_{\mathrm{ridge}}$ & 0 & \cellL 0 ($10^{-14}$ with the random $\Win$) & 0 \\ \noalign{\vskip 4pt}
Range of the varied parameter & $\hat\theta$, $\varepsilon$ & \cellL Method 1: $0 \le \hat\rho \le 60$\newline Method 2: $0.8 \le \varepsilon \le 1.05$ & \cellL $0.02 \le \hat a \le 0.40$\newline $0.1 \le \hat c \le 10$ & $0 \le \hat\rho \le 45$ \\
Step of the varied parameter & --- & \cellL Method 1: 0.1\newline Method 2: 0.0005 & \cellL 0.01 ($\hat a$)\newline 0.1 ($\hat c$) & 0.1 \\
\cellL Length of the trajectories used for the classification (steps) & --- & \cellL 6000\newline (the first 1500 are discarded) & \cellL 15000\newline (the first 7500 are discarded) & \cellL 6000\newline (the first 1500 are discarded) \\
\cellL Length used to compute Lyapunov exponents (steps) & --- & 4000 & 20000 & 4000 \\
\cellL Poincar\'e section (coordinate whose local maxima are taken) & --- & $z$ & $x$ & $x$ \\
\end{tabular}
\end{ruledtabular}
\end{table*}

This appendix describes the settings common to the three numerical experiments of Sec.~\ref{sec:results}. The values for each experiment are listed in Table~\ref{tab:settings}.

The time series of the target systems were obtained by numerical integration with the eighth-order Dormand--Prince method (DOP853) \cite{Hairer1993-ln} at a fixed step of $\Delta t / 2$, and were recorded at every sampling interval $\Delta t$.

The entries of the reservoir transition matrix $\bA$ were drawn from the uniform distribution on $[-1, 1]$. The matrix was then made symmetric by adding its transpose and scaled so that its spectral radius $\varrho_{\bA}$ equals the value in Table~\ref{tab:settings}. The bias is $\bb = 0.01\,(1, \dots, 1)^\top$. The columns of the anchoring $\Win$ (Sec.~\ref{sec:rc}) were taken from a three-dimensional invariant subspace of $\bA$, and the norm of each column was set to the input scaling $\gamma$ in Table~\ref{tab:settings}. With full observation, the columns of the anchoring $\Win$ were the eigenvectors associated with the three smallest eigenvalues of $\bA$. With partial observation, the two largest eigenvalues of $\bA$ were first replaced with the pair $e^{\pm i\pi/32}$ on the unit circle (preshaping \cite{Oishi2026-as}). The column of the anchoring $\Win$ was then a combination of a basis of the invariant subspace associated with this pair and the next largest eigenvalue, with coefficients drawn from a normal distribution.

The entries of the random $\Win$ were drawn from the uniform distribution on $[-1, 1]$. Each column was normalized to unit norm and then multiplied by the input scaling $\gamma$ (Table~\ref{tab:settings}). For each of the realizations, $\bA$ was generated again and the input layer $\Win$ was constructed from it in the same way.

For training, we used the time series of the trajectory from the initial condition in Table~\ref{tab:settings} at each training parameter value. With the reservoir initialized at the zero vector, the reservoir state was updated by Eq.~(\ref{eq:reservoir}) with this time series as input. To remove the effect of the initial state, the reservoir states of the first $T_{\mathrm{warm}}$ steps (warmup) were discarded, and the readout $\Wout$ was obtained from the reservoir states of the following $T_{\mathrm{train}}$ steps by
\begin{equation}
\Wout = \operatorname*{arg\,min}_{\bW} \; \sum_{n} \big\| \bW \br_n - \bu_n \big\|^2 + \beta_{\mathrm{ridge}}\, \| \bW \|_{\mathrm{F}}^2 .
\label{eq:ridge}
\end{equation}
Here the sum is taken over these $T_{\mathrm{train}}$ steps, and $\beta_{\mathrm{ridge}}$ is the regularization parameter of ridge regression \cite{Bishop2006-kv} (Table~\ref{tab:settings}). In most cases, however, we used linear regression with $\beta_{\mathrm{ridge}} = 0$.

To classify the dynamics at each parameter value qualitatively (fixed point, periodic orbit, torus, chaos, or diverged), we followed trajectories of the closed-loop RC from several initial states. We first found the fixed points of the closed-loop RC by Newton's method. As initial states, we used states taken from the reservoir states during training (8 for the Lorenz system, and 4 from each of the three training parameter values for the R\"ossler system) and points displaced slightly from each unstable fixed point along its unstable direction. Because we used only a limited number of initial states, this procedure does not guarantee that all coexisting attracting sets are found.

We classified a trajectory as diverged when, after the transient, its output $\hat{\bu}$ left the range of the target system, even if it remained bounded, or when the reservoir state saturated at the limits of $\tanh$. For each coordinate, this range is the interval between the minimum and the maximum taken by the trajectories on the attracting sets of the target system over the whole parameter range in Table~\ref{tab:settings}, widened on both sides by 0.1 times its length.

We classified the other trajectories from their Lyapunov exponents and their Poincar\'e sections. The length of the trajectories used for the classification and the length used for computing the Lyapunov exponents \cite{Shimada1979-mv, Benettin1980-tk} are given in Table~\ref{tab:settings}. The Poincar\'e section consists of the points at which one coordinate of the trajectory (Table~\ref{tab:settings}) takes a local maximum. A trajectory was classified as a fixed point when it converged to a point, as chaotic when its largest Lyapunov exponent exceeded a positive threshold, as a periodic orbit of period $k$ ($k \le 8$) when the points of the section split into $k$ clusters that are visited in a fixed order, and as a torus when it had no such period, two Lyapunov exponents close to zero, and section points on a closed curve.

We classified a trajectory as unresolved when none of these labels applied. This category includes orbits with a period above 8 and trajectories that have not yet converged. For details of the classification and of the detection of bifurcations, see the implementation in the public code.

\section{Lorenz system (Sec.~\ref{sec:lorenz})}
\label{app:lorenz}

This appendix gives the details of the setup of Sec.~\ref{sec:lorenz}.

The training time series were generated with the settings in Table~\ref{tab:settings} [Figs.~\ref{fig:lorenz-m1}(a) and \ref{fig:lorenz-m1}(b)]. At each training parameter value, the reservoir was driven by each of the four trajectories according to the procedure of Appendix~\ref{app:common}, and the reservoir states after the warmup of the four trajectories were concatenated to obtain the readout $\Wout$.

We next describe how bifurcations were detected. Local bifurcations were detected from the eigenvalues of the Jacobian matrix at the fixed points. At each value of $\hat\rho$ ($\varepsilon$ in Method 2), we found the fixed points of the closed-loop RC by Newton's method and computed the eigenvalues of the Jacobian matrix there. A pitchfork bifurcation was detected when a real eigenvalue at the RC's fixed point that corresponds to the origin of the target system crossed the unit circle at $+1$ and, after the crossing, the unstable fixed point remained and two stable fixed points appeared near it. A discrete Hopf (Neimark--Sacker) bifurcation was detected when a pair of complex conjugate eigenvalues of the Jacobian matrix at $\hat C_\pm$ crossed the unit circle. The discrete Hopf bifurcation was classified as supercritical when a trajectory of the closed-loop RC started near the destabilized $\hat C_\pm$ converged to a periodic orbit around $\hat C_\pm$, and as subcritical when it converged to another attracting set.

\begin{figure}
\includegraphics[width=\linewidth]{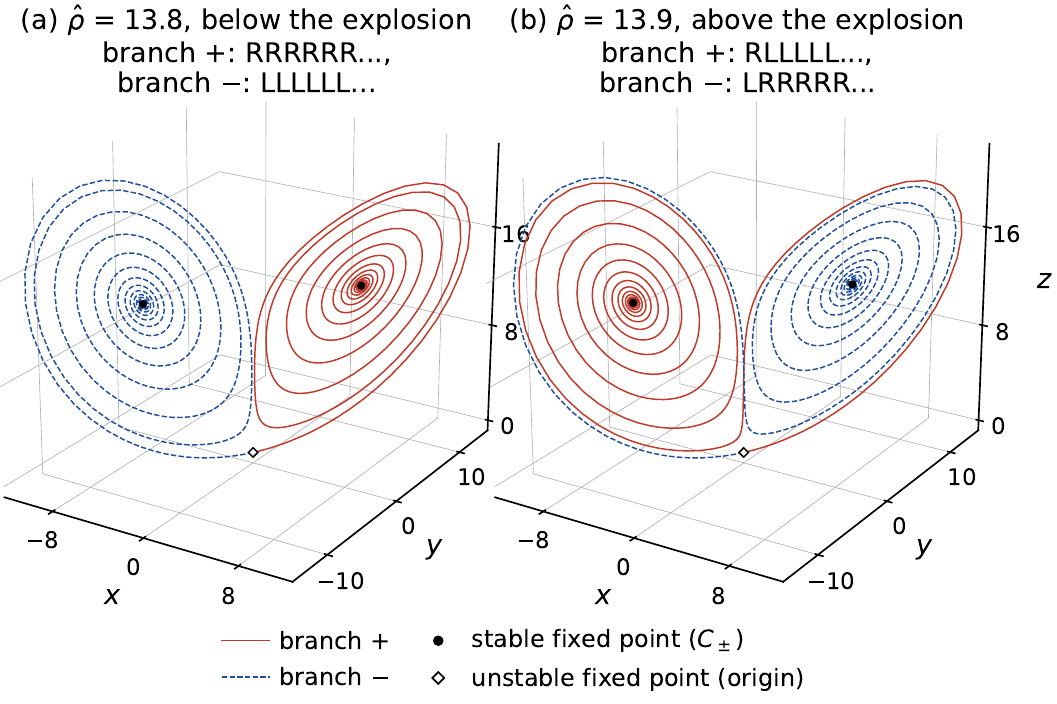}
\caption{\label{fig:separatrix}Separatrix method for locating the homoclinic explosion in the RC of Fig.~\ref{fig:lorenz-m1}. The two branches of the unstable manifold of the RC's fixed point that corresponds to the origin are shown for their first 20 time units: branch $+$ leaves toward $x > 0$ and branch $-$ toward $x < 0$. The sequences in the panel titles record the side visited at successive turns (R, $x > 0$; L, $x < 0$). (a) $\hat\rho = 13.8$. Each branch converges to the stable fixed point $\hat C_\pm$ on the side where it started. (b) $\hat\rho = 13.9$. Each branch makes one turn on its own side and then moves to the opposite side. The homoclinic explosion is estimated to lie between these two values.}
\end{figure}

The position of the homoclinic explosion was obtained by the separatrix method \cite{Sparrow1982-tw} (Fig.~\ref{fig:separatrix}). We started two trajectories from points displaced by $10^{-6}$ from the RC's fixed point that corresponds to the origin, on both sides along its most unstable direction, and followed them for 500 time units. We determined whether each trajectory moved to the opposite side. Before the homoclinic explosion, each trajectory converges to the fixed point $\hat C_\pm$ on the side where it started [Fig.~\ref{fig:separatrix}(a)]. After the explosion, it makes one turn on its own side, crosses to the opposite side, and approaches the fixed point there [Fig.~\ref{fig:separatrix}(b)]. The homoclinic explosion was estimated to lie between the two adjacent values of $\hat\rho$ at which this change occurs.

Applying the same procedure to the time-$\Delta t$ map of the target system integrated with DOP853, we found the pitchfork bifurcation between $\rho = 1.0$ and $1.1$ ($\rho = 1$ in the literature \cite{Sparrow1982-tw}), the homoclinic explosion between $\rho = 13.9$ and $14.0$ (13.926), the appearance of the chaotic attractor at $\rho = 23.8$ (24.06), and the Hopf bifurcation between $\rho = 24.7$ and $24.8$ (24.74). In this paper, we compare the positions of the bifurcations of the RC with these values of the target system.

\begin{figure}
\includegraphics[width=\linewidth]{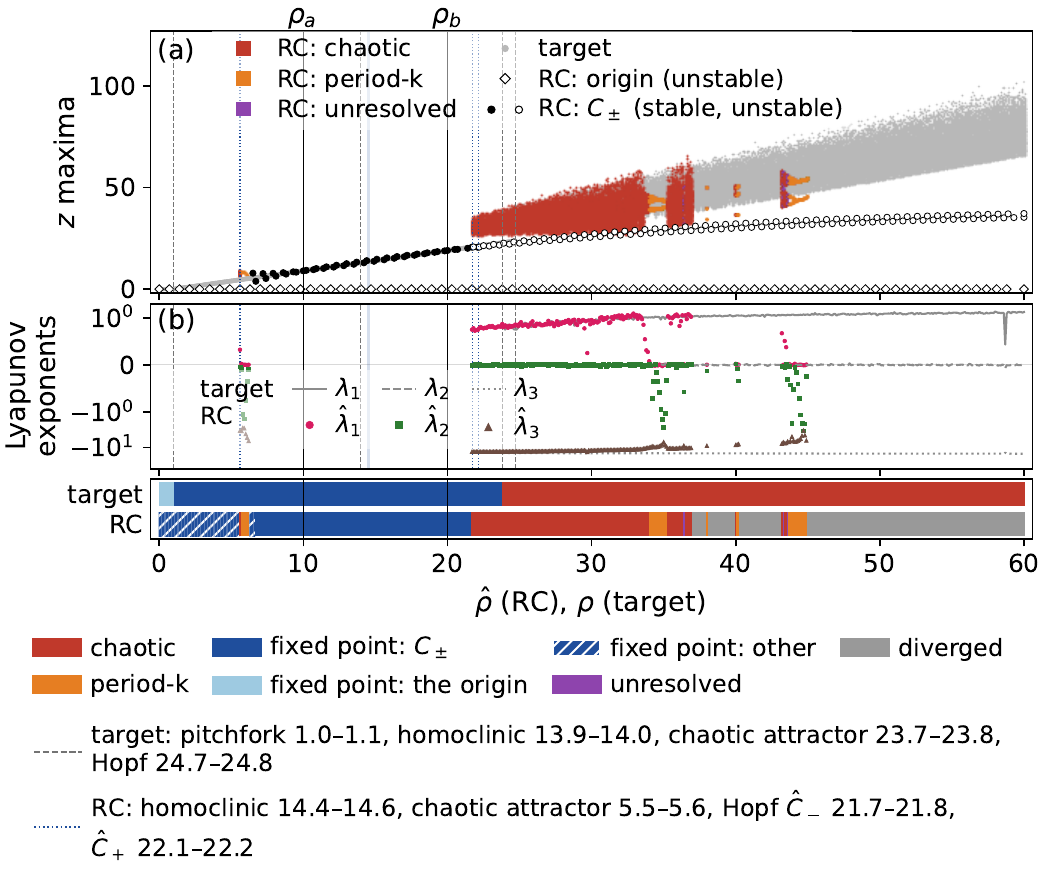}
\caption{\label{fig:lorenz-random}Method 1 with the random $\Win$. The reservoir is the same realization as in Fig.~\ref{fig:lorenz-m1}, and only the input layer differs. Panels (a) and (b) correspond to Figs.~\ref{fig:lorenz-m1}(e) and \ref{fig:lorenz-m1}(f), with the same symbols and lines. The RC's fixed point that corresponds to the origin is never stable, and the pitchfork bifurcation is not observed. The chaotic attractor appears, and the discrete Hopf bifurcations occur, at smaller $\hat\rho$ than in the target system (positions listed at the bottom).}
\end{figure}

Figure~\ref{fig:lorenz-random} shows the result obtained by replacing only the input layer with the random $\Win$ in the same realization of the reservoir as in Fig.~\ref{fig:lorenz-m1}. In this realization, $C_\pm$ were reproduced at the two training parameter values, but the RC's fixed point that corresponds to the origin was not stable at any $\hat\rho$, and the pitchfork bifurcation was not observed. The chaotic attractor appeared at $\hat\rho = 21.7$ (23.8 for the target system by the same procedure), and a chaotic attractor was also found at a single grid point, $\hat\rho = 5.6$. The discrete Hopf bifurcations of $\hat C_-$ and $\hat C_+$ occurred between $\hat\rho = 21.7$ and $21.8$ and between $22.1$ and $22.2$, respectively (between 24.7 and 24.8 for the target system). These positions were smaller than those of the target system. For $\hat\rho \le 6.6$, the trajectories converged to fixed points that correspond to neither the origin nor $C_\pm$, or to a periodic orbit that the target system does not have. The trajectories also began to diverge at $\hat\rho = 37.0$.

\begin{figure}
\includegraphics[width=\linewidth]{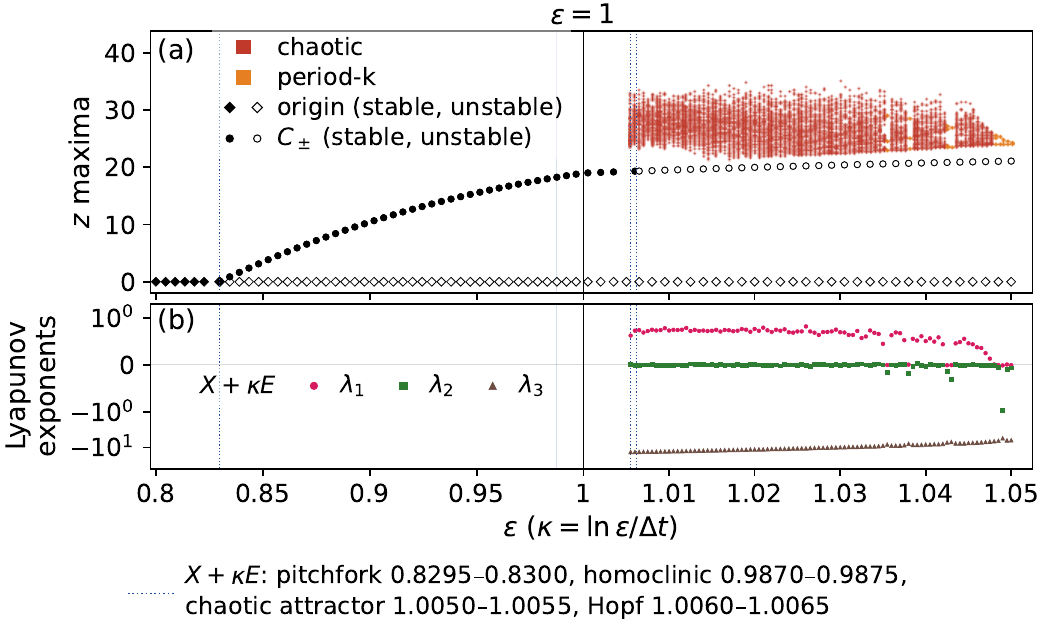}
\caption{\label{fig:euler}Bifurcations of the family $X + \kappa E$, where $X$ is the vector field of the Lorenz system at $\rho = 20$, $E(\bu) = \bu$ is the Euler vector field, and $\kappa = \ln \varepsilon / \Delta t$. (a), (b) Local maxima of $z$ and Lyapunov exponents as functions of $\varepsilon$, in the same format as Figs.~\ref{fig:lorenz-m2}(a) and \ref{fig:lorenz-m2}(b), calculated by the same procedure as for the target system. The solid vertical line marks $\varepsilon = 1$ ($\kappa = 0$), where the system is the Lorenz system at $\rho = 20$.}
\end{figure}

Figure~\ref{fig:euler} shows the bifurcation diagram of the family $X + \kappa E$ used in Sec.~\ref{sec:lorenz} to interpret Method 2. Here $X$ is the vector field of the Lorenz system at $\rho = 20$, $E(\bu) = \bu$ is the Euler vector field, and $\kappa = \ln \varepsilon / \Delta t$. We applied the same procedure as for the target system to this family, over the same range and with the same step of $\varepsilon$ as in Method 2. As $\varepsilon$ increased, the pitchfork bifurcation, the homoclinic explosion, the appearance of the chaotic attractor, and the Hopf bifurcation of $C_\pm$ occurred in this order.

\begin{figure*}
\includegraphics[width=\linewidth,height=0.67\textheight,keepaspectratio]{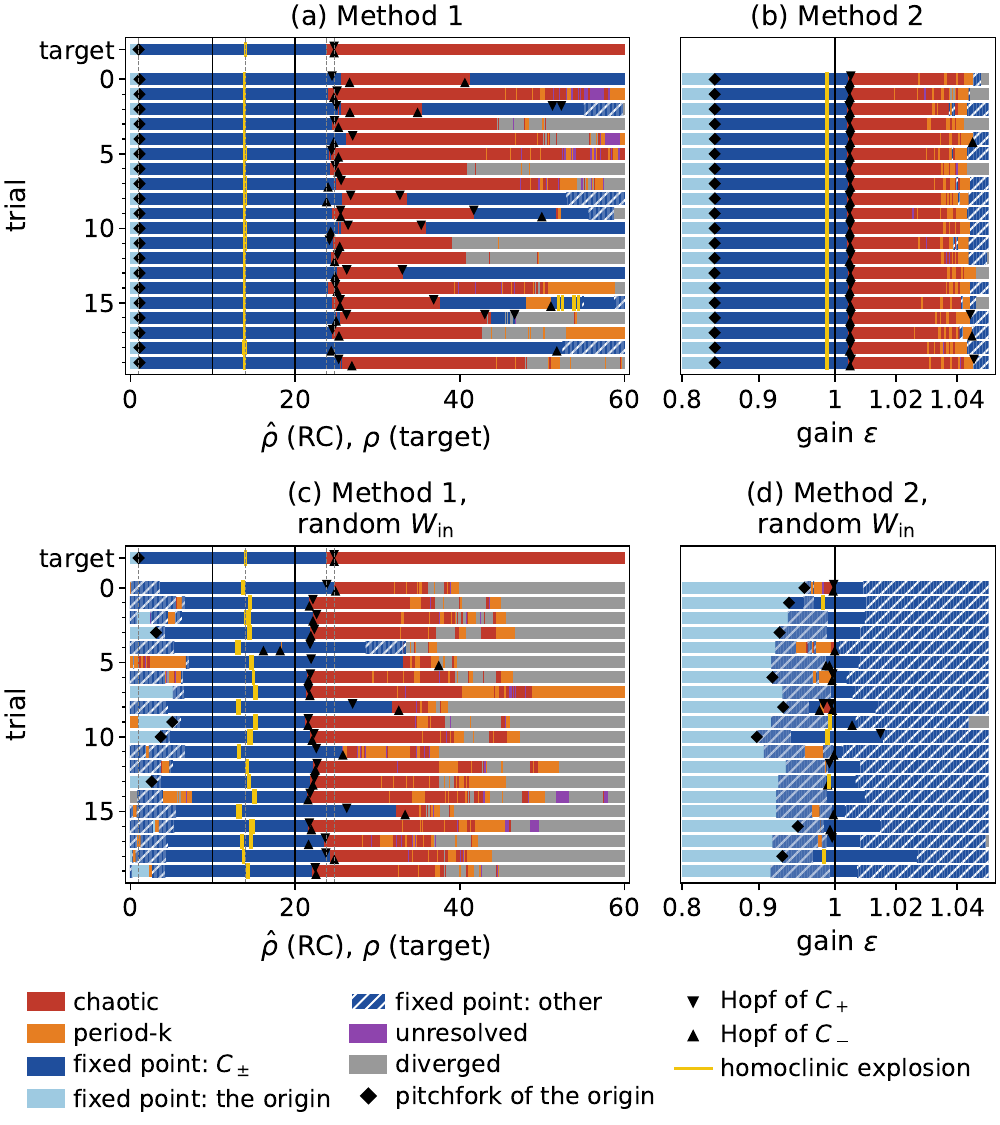}
\caption{\label{fig:trials}Routes to chaos in 20 independent realizations of the RC. Each row is one realization (labeled ``trial''), and its horizontal colored bar shows the type of attracting set at each parameter value; the top row in (a) and (c) is the target system. (a) Method 1 and (b) Method 2 with the anchoring $\Win$. (c), (d) The same with the random $\Win$. Solid vertical lines mark the training parameter values in (a) and (c) and $\varepsilon = 1$ in (b) and (d); dashed lines mark the bifurcations of the target system. In (b) and (d), the horizontal axis is stretched for $\varepsilon > 1$.}
\end{figure*}

We repeated the experiments of Figs.~\ref{fig:lorenz-m1} and \ref{fig:lorenz-m2} for 20 realizations of the RC (Fig.~\ref{fig:trials}). The route to chaos was considered to be successfully reproduced when the pitchfork bifurcation, the homoclinic explosion, and the appearance of the chaotic attractor occurred in this order and both $\hat C_+$ and $\hat C_-$ underwent subcritical discrete Hopf bifurcations. With the anchoring $\Win$, the route was reproduced in 19 realizations in Method 1 and in all 20 in Method 2. With the random $\Win$, it was reproduced in only 4 in Method 1 and in none in Method 2.

\section{R\"ossler system (Sec.~\ref{sec:rossler})}
\label{app:rossler}

This appendix gives the details of the setup of Sec.~\ref{sec:rossler}.

\begin{figure}
\includegraphics[width=\linewidth]{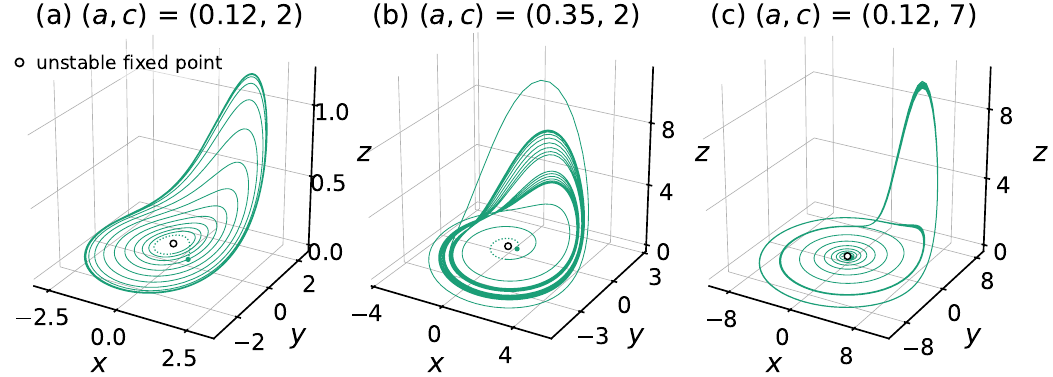}
\caption{\label{fig:rossler-data}Training data for the R\"ossler system. Trajectories of the target system from the initial condition $(0.5, 0, 0)$ (dot) at the three training parameter values (dotted, warmup; solid, used for training). Each trajectory converges to a periodic orbit.}
\end{figure}

The training time series were generated with the settings in Table~\ref{tab:settings} (Fig.~\ref{fig:rossler-data}). The initial condition lies close to the equilibrium near the origin, and the trajectory leaves it and approaches a periodic orbit. Because the transient is not discarded, the training time series contain both this transient and the periodic orbit, and contain no chaotic trajectory. From these time series, the readout $\Wout$ was obtained by the procedure of Appendix~\ref{app:common}.

The Zero-Hopf point of the R\"ossler system is the point at which a fold bifurcation and a Hopf bifurcation of the equilibrium near the origin occur simultaneously, that is, the point where the curve of fold bifurcations meets the curve of Hopf bifurcations \cite{Barrio2009-zy, Kuznetsov2004-pg}. To locate the corresponding point of the RC, we followed the fixed point of the RC that corresponds to this equilibrium by pseudo-arclength continuation \cite{Keller1977-ei}. Specifically, for each value of $\hat a$, we applied the continuation to the fixed-point equation of the closed-loop RC, treating $\hat c$ as an unknown, and obtained the curve of fold bifurcations and the curve of discrete Hopf bifurcations [Fig.~\ref{fig:rossler}(e)]. The point where these two curves meet is considered to be the Zero-Hopf point of the RC. For details of the implementation, see the public code.

The type of a chaotic attractor was determined from the shape of its return map. On a chaotic attractor of the R\"ossler system, a trajectory spirals outward around the equilibrium. Once it has moved far enough outward, it rises in the $z$ direction and returns inward. In this process the bundle of trajectories forms a band, which is folded onto itself. The type of the attractor is distinguished by how the returning band is twisted when it merges with the original band \cite{Letellier1995-ll}. In a spiral attractor, the returning band consists of two parts, one that returns without a twist and one that returns with a half twist. In a screw attractor, a third part that returns with a full twist is added. This difference appears in the shape of the return map. The return map is a curve with one extremum for a spiral attractor [Fig.~\ref{fig:rossler}(f)], a curve with two extrema for a screw attractor [Fig.~\ref{fig:rossler}(g)], and a curve with three or more extrema for a funnel attractor \cite{Barrio2009-zy}.

The return map was constructed from the sequence $y_1, y_2, \dots$ of successive local minima of $y$ along a trajectory, as the relation between $y_n$ and $y_{n+1}$. For the target system, we discarded the first 500 time units and followed the trajectory until 2000 minima were collected. For the RC, we ran 250000 steps and discarded the first 10000. Because a time series is a discrete sequence with sampling interval $\Delta t$, each minimum was obtained by interpolation with the parabola through the smallest sample and its two neighbors. Barrio \textit{et al.} used as the Poincar\'e section the plane $x = (c - \sqrt{c^2 - 4ab})/2$ through the equilibrium near the origin \cite{Barrio2009-zy}. In part of the parameter range considered here, however, a trajectory that returns close to the equilibrium fails to reach this plane and crosses it only after another turn around the equilibrium. We observed that the return map then becomes discontinuous. We therefore used the local minima of $y$ instead.

For the RC with the random $\Win$, the readout was obtained by ridge regression ($\beta_{\mathrm{ridge}} = 10^{-14}$), because without regularization the trained periodic orbits could not be reproduced in the closed loop. With regularization, the RC with the random $\Win$ reproduced the periodic orbits at the three training parameter values. The type of attracting set, however, agreed with that of the target system at only 1380 of the 3900 points of the plane, far fewer than the 3076 points for the RC with the anchoring $\Win$ [Fig.~\ref{fig:rossler}(c)].

\section{Lorenz system under partial observation (Sec.~\ref{sec:partial})}
\label{app:partial}

This appendix gives the details of the setup of Sec.~\ref{sec:partial}.

\begin{figure}
\includegraphics[width=\linewidth]{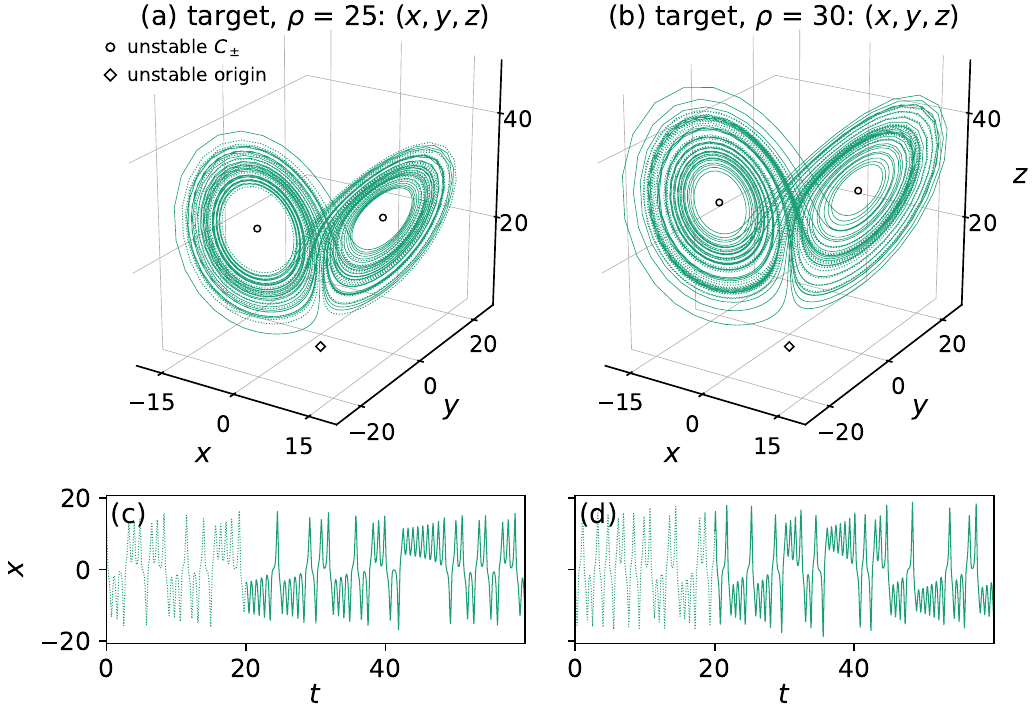}
\caption{\label{fig:partial-data}Training data for the partially observed Lorenz system. (a), (b) Trajectories of the target system on the chaotic attractor at the training parameter values $\rho_c = 25$ and $\rho_d = 30$. (c), (d) Time series of $x$, the only variable given to the RC (dotted, warmup; solid, used for training).}
\end{figure}

The training time series were generated with the settings in Table~\ref{tab:settings} (Fig.~\ref{fig:partial-data}). Only the $x$ component of the trajectory on the chaotic attractor was used, after the transient was discarded. From these time series, the readout $\Wout$ was obtained by the procedure of Appendix~\ref{app:common}.

Method 1 relies on the reproduction of the dynamical system at each training parameter value (Sec.~\ref{sec:partial}). This reproduction was evaluated by the following three criteria: (i) the prediction of the closed-loop RC remains valid for at least 2 Lyapunov times \cite{Vlachas2020-ob}, (ii) the maximum of $|x|$ is at most 1.25 times that of the target system, and (iii) the three Lyapunov exponents are close to those of the target system (the first between 0.5 and 1.6 times the target value, the absolute value of the second at most 0.2, and the third between 0.4 and 1.6 times the target value). With the RC that uses the anchoring $\Win$ and preshaping, 19 of the 20 realizations met these criteria at both training parameter values, whereas 4 did with the standard RC, which uses the random $\Win$ without preshaping.

\begin{figure*}
\includegraphics[width=\linewidth,height=0.70\textheight,keepaspectratio]{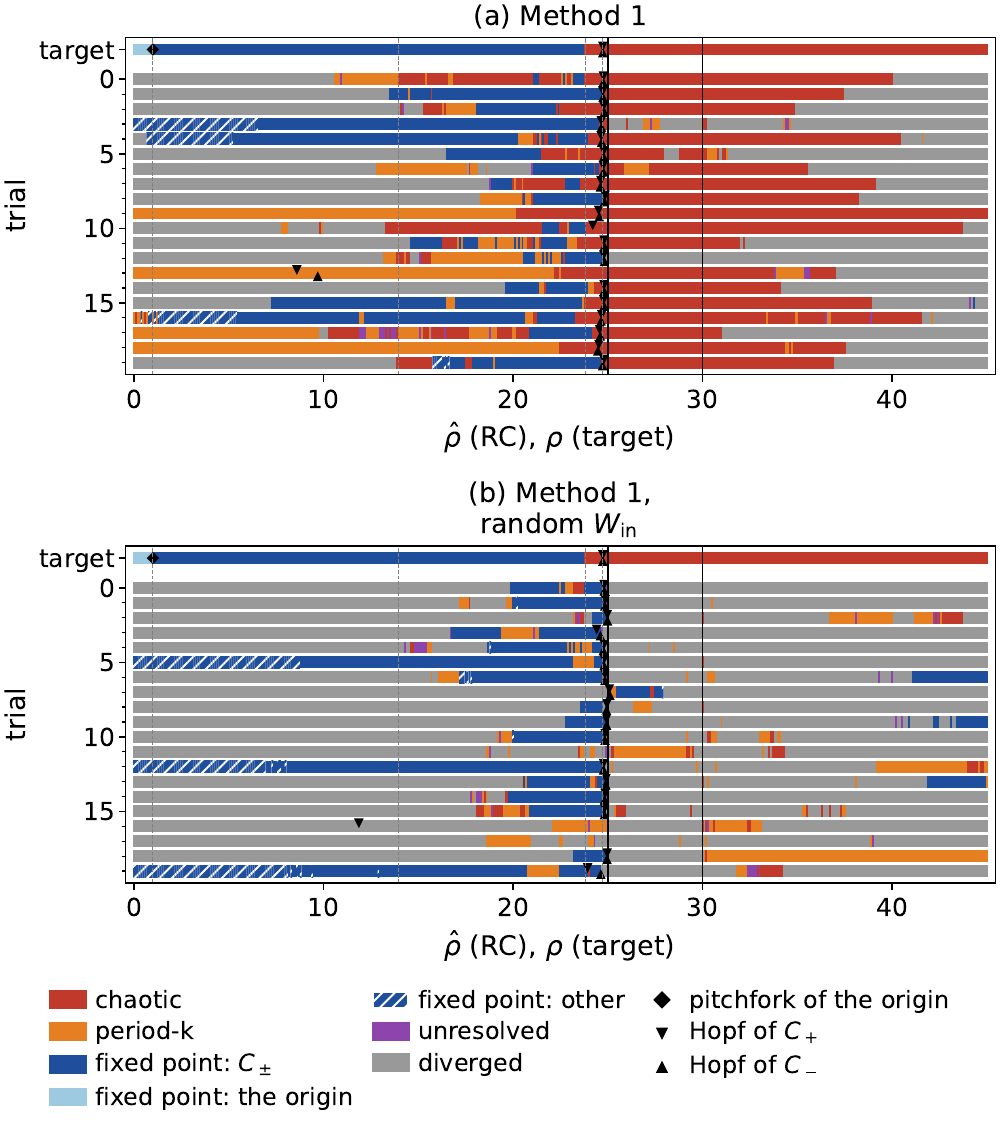}
\caption{\label{fig:partial-trials}Routes in 20 realizations of the RC for the partially observed Lorenz system, shown as in Fig.~\ref{fig:trials}. (a) RC with the anchoring $\Win$ and preshaping. (b) Standard RC, with the random $\Win$ and without preshaping. Solid vertical lines mark the training parameter values, and dashed lines mark the bifurcations of the target system.}
\end{figure*}

The reproduction of the family by Method 1 was evaluated by the following three criteria: (i) a chaotic attractor appears at every $\hat\rho$ between the two training parameter values, (ii) the value of $\hat\rho$ at which the chaotic attractor disappears as $\hat\rho$ is decreased lies within 1.5 of the value 24.06 in the literature \cite{Sparrow1982-tw}, and (iii) the fixed points $\hat C_\pm$ appear just below this value. With the RC that uses the anchoring $\Win$ and preshaping, the reproduction succeeded in 9 of the 20 realizations, and with the standard RC in none. Of the 11 realizations in which it did not succeed, $\hat C_\pm$ did not appear just below this value in 4, this value was more than 1.5 away from 24.06 in 3, and the chaotic attractor disappeared between the two training parameter values in 4. The routes of the 20 realizations are shown in Fig.~\ref{fig:partial-trials}.

\clearpage
\bibliography{paperpile}

\end{document}